\documentclass[trackchanges]{aastex701}

\usepackage{booktabs}
\usepackage[table]{xcolor}
\usepackage{array}
\usepackage{tabularx}
\usepackage{graphicx}

\usepackage{amsmath}
\usepackage{blindtext}
\nolinenumbers

\begin{document}

\title{\boldmath{Pop-III Stars and their Remnant Black Holes: \\ The First Joint Constraints from JWST and LIGO-Virgo-KAGRA Stochastic Gravitational Wave Background}}

\author[orcid=0009-0007-4664-4820]{Harsh Mehta}
\email[show]{harsh.mehta@tifr.res.in}  
\affiliation{Department of Astronomy and Astrophysics, Tata Institute of Fundamental Research, 1, Homi Bhabha Road, Mumbai, 400005, India}

\author[orcid=0009-0005-9881-1788]{Mohit Raj Sah}
\email[show]{mrsah@asiaa.sinica.edu.tw (Corresponding author)}  
\affiliation{Academia Sinica Institute of Astronomy and Astrophysics, No. 1, Sec. 4, Roosevelt Road, Taipei 106216, Taiwan,
R.O.C}

\author[orcid=0000-0002-3373-5236]{Suvodip Mukherjee} 
\email[show]{suvodip@tifr.res.in}

\affiliation{Department of Astronomy and Astrophysics, Tata Institute of Fundamental Research, 1, Homi Bhabha Road, Mumbai, 400005, India}

\begin{abstract}
Discoveries of numerous bright UV-luminous galaxies at high redshifts in the Universe from the James Webb Space Telescope (JWST) have provided hints towards possible scenarios of early first-generation stars (called Pop-III). Though direct evidence of Pop-III stars is difficult to obtain observationally at high redshifts, a potential independent window to discover their existence is through the remnant black holes from these stars in the stochastic gravitational wave background (SGWB) accessible from LIGO-Virgo-KAGRA (LVK) observations. We make the first joint inference of the signature of Pop-III stars produced at high redshifts in the  Universe by using observations from JWST and LVK data from the third, and the first 
part of the fourth observing runs, and impose the first upper limit on the binary black hole (BBH) merger rate of approximately 
$790~{\rm Gpc}^{-3}\,{\rm yr}^{-1}$ at a reference redshift of 
$z=1$ at the $95\%$ C.I., for different astrophysical delay time distributions and mass models. This provides the first such multi-messenger view of the high-redshift pop-III stellar population and provides a new avenue for such joint studies in the future by combining both electromagnetic and gravitational wave observations.  
\end{abstract}

\section{Introduction} 
The frontier of the standard model of cosmology is primarily based on the observations from different cosmic probes such as the cosmic microwave background (CMB) from the epoch of recombination at a cosmic redshift $z\sim 1090$  and the mid-redshift probes primarily below $z<6$ through photometric and spectroscopic surveys. However, a large cosmic epoch between redshifts $z \in 6-1090$ was not directly observed in the last few decades, which started changing with the relatively recent observations from the James Webb Space Telescope (JWST) \citep{sabelhaus2004overview}. Recent JWST observations have revealed unexpectedly luminous high-redshift galaxies at $z>6$ \citep{labbe2023population,harikane2025jwst}, raising questions about the standard cosmological model \citep{aghanim2020planck} and motivating a reassessment of theoretical models for the formation of the first stars and galaxies. Potential explanations for the observed excess include modifications to the small-scale matter power spectrum, such as axion clustering, primordial black holes (PBHs), and non-standard inflationary scenarios, as well as enhanced star-formation efficiencies and bursty stellar emission at high redshifts \citep{garcia2017primordial,fakhry2025high,Chakraborty:2025cbs}. Joint analyses of patchy kinetic Sunyaev--Zel'dovich (kSZ) and CMB lensing observables offer a means to distinguish between these cosmological and astrophysical explanations \citep{Mehta:2025xwf}. Recent work further demonstrates that modified cosmology alone is strongly disfavoured as an explanation of the JWST observations by constraints from Planck and the Atacama Cosmology Telescope (ACT) CMB lensing and kSZ measurements \citep{mehta2026cmbsecondarymeasurementsrule}.

Another possible explanation lies in the production of the first-generation stars (called as the population-III (pop-III) stars) at early redshifts which starts producing significant fractions of UV luminosity in the galaxies, making them brighter to be detected by JWST, and making them abundant enough by allowing to form galaxies in dark matter halos of lighter masses  \citep{Yajima2023, Ventura2024}. The explanation of the early onset of pop-III stars at lighter halos would not only leave its signatures on the galaxy, but also on the UV photon budget at those redshifts in the inter-galactic medium (IGM) which can cause early beginning of reionization, than previously assumed. The impact of early reionization on cosmic probes was recently studied, and possible measurable signatures are calculated under different astrophysical scenarios. Though these are indirect evidence of the pop-III stars, smoking-gun signatures of the pop-III stars are not yet confirmed, and whether the mass distribution is top-heavy or bottom-heavy remains unknown.

A complementary probe of the high-redshift Universe which can directly probe signatures of pop-III stars (or the stellar graveyard) is the gravitational wave (GW) signal from coalescing binaries \citep{Belczynski:2016ieo, Inayoshi:2016hco, PhysRevD.110.023017}. The presence of a sufficiently large number of population-III stars, which are primarily metal-poor and expected to give rise to black holes (BHs) of heavier masses, also extends beyond the theoretically expected PISN mass gap \citep{Mapelli:2020vfa}. The GWs from these sources contribute through two channels: well-detected individual events and an unresolved discrete time-dependent stochastic GW background (SGWB). The former is highly effective in detecting the individual source properties of the binaries and, at relatively high redshifts, it is mostly inaccessible with the currently operational detectors. The second one receives contributions from all possible sources at high redshift, and this can be accessible from the currently operational detectors if it is a bright signal due to plenty of binary BHs from pop-III stars being present. 

\begin{figure}[h!]
    \centering
    \includegraphics[width=0.5\textwidth]{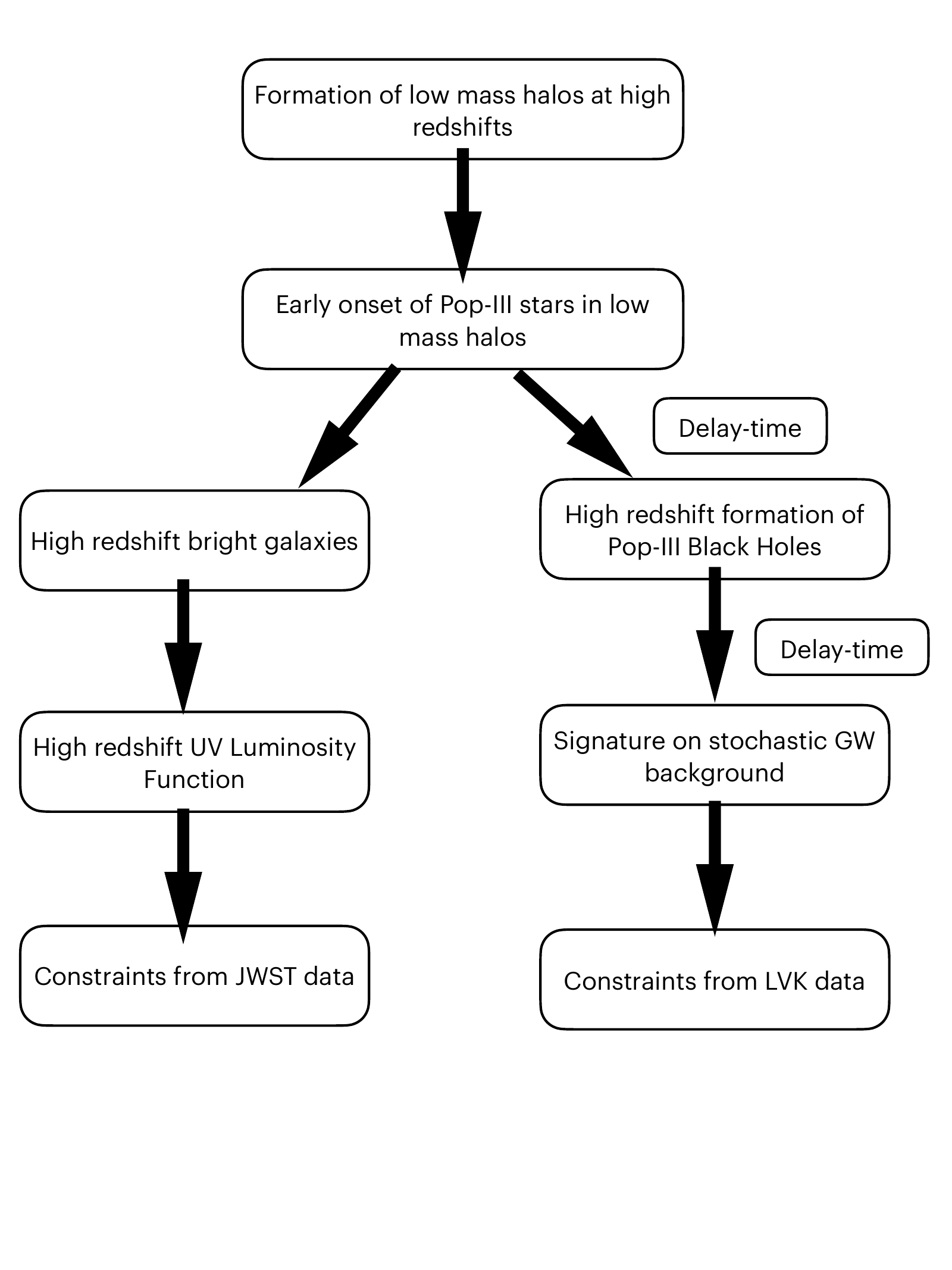}
    \caption{A block diagram showing the basic concept behind the joint study of the high redshift pop-III population of stars using both JWST observations and LVK SGWB data.}
    \label{fig:schematic}
\end{figure}

As a result, an exciting opportunity opens to decipher the mystery of high-redshift observations found by JWST by probing the underlying physical mechanisms using different cosmic messengers. The proposed scenario of sufficiently early formation of black hole remnants from metal-poor Pop-III stars would lead to two effects on the BH distribution: (i) the presence of heavier-mass BHs at high redshift, (ii) making them numerous in number, as they can form in lighter dark matter halos. The composite effect of these two would lead to two distinct effects on the SGWB: firstly, the background would appear brighter, as more signals are contributing; secondly, it would induce a clinching signature in the correlation between different frequencies of the SGWB due to the breakdown of time-translation symmetry of the SGWB, as heavier sources will produce shorter signals that are not continuous in time \citep{Mukherjee:2019oma,sah2024non}. A schematic diagram on the basic principle behind this work is shown in Fig. \ref{fig:schematic}. If the high-redshift, low-mass halos constitute the early onset of pop-III stars, it can drive two observational consequences: on one hand, it can produce bright galaxies and hence a high UV luminosity function which is observable from JWST, and on the other hand, it can produce high-mass pop-III black holes which can contribute towards a pop-III binary black hole (BBH) population which can contribute towards SGWB signal for different scenarios of merger rate which is controlled by the delay time distribution capturing the time difference between the formation of stars to the merger of BHs. As a result, the astrophysical pop-III model which can produce the JWST observations should be consistent with the SGWB signal amplitude arising from the pop-III BBHs formation efficiency. In this analysis, we show for the first time the constraints on the merger rate at high redshift in the Universe, including the pop-III contribution expected to explain the JWST observations, as a function of the BH mass.  The signature of the pop-III BBHs on the SGWB data can be tested for the models that agree with the findings by JWST with the help of this new method for both top-heavy and bottom-heavy BH mass distributions. This new way of inferring the high-redshift Universe using probes from multiple messengers would bring direct evidence for the presence of pop-III BHs, which is now expected given the high-redshift JWST observations. In this work, 
we adopt natural units, $\hbar=c=k_B=1$, and the Planck 2018 cosmological parameters \citep{aghanim2020planck}, if not mentioned otherwise. 

\section{Pop III Stars and the Origins of High-Redshift JWST Sources}
The discovery of unexpectedly luminous high-redshift galaxies by JWST has raised questions about whether their ultraviolet luminosity functions (UVLFs) can be explained within conventional galaxy-formation models or require additional sources of UV emission. Without modifying the cosmological matter power spectrum, early formation of Pop-III stars—the first generation of metal-free stars—offers a potential explanation, as these populations can produce enhanced UV luminosities per unit star-formation rate. However, uncertainties in their formation efficiency, star-formation duty cycle, and transition to metal-enriched populations allow for a range of possible UVLF predictions \citep{sun2023bursty, Venditti2025}. In this work, we develop a phenomenological model of Pop-III-hosting dark matter halos and their UV emission to test whether they can reproduce the high-redshift JWST UVLF.

\subsection{Modelling the UV Luminosities from Pop-III stars} 
\label{sec:popiii_uvlf}
We investigate whether the observed UVLFs of high-redshift galaxies can be explained by a population of Pop-III sources. To this end, we develop a phenomenological model connecting their UV emission to host dark matter halos and constrain its parameters using JWST UVLF measurements. We perform independent analyses at $z=7,8,10,$ and $12$ to examine the evolution of Pop-III source properties across cosmic time.

The model UVLF, $\Phi_{\rm UV}^{\rm III}$, represents the comoving number density of sources per unit UV absolute magnitude. It is computed by integrating the halo mass function, $dn/dM_{\rm h}$, weighted by the probability distribution of UV magnitudes, $P(M_{\rm UV}\mid M_{\rm h},z)$, at fixed halo mass:
\begin{equation}
\Phi_{\rm UV}^{\rm III}(M_{\rm UV},z)
=
\int_{M_{\rm h,min}}^{M_{\rm h,max}}
\frac{dn}{dM_{\rm h}}(M_{\rm h},z)
P(M_{\rm UV}\mid M_{\rm h},z)\,dM_{\rm h}.
\label{eq:popiii_uvlf}
\end{equation}
This is evaluated using the \texttt{hmf} package \citep{Murray:2021} with the Sheth--Mo--Tormen prescription \citep{ShethTormen2002}. We consider halo masses in the interval $10^6\leq M_{\rm h}/M_\odot\leq10^{12}$, sampled uniformly in $\log_{10}M_{\rm h}$ with a spacing of $0.01$ dex in this analysis. We assume that the conditional probability distribution of UV magnitudes at a given halo mass is Gaussian \citep{Whitler2020},
\begin{equation}
P(M_{\rm UV}\mid M_{\rm h},z)
=
\frac{1}{\sqrt{2\pi}\sigma_{\rm UV}(M_{\rm h})}
\exp\left[
-\frac{\left(M_{\rm UV}
-\overline{M}_{\rm UV}(M_{\rm h})\right)^2}
{2\sigma_{\rm UV}^2(M_{\rm h})}
\right],
\label{eq:popiii_conditional_pdf}
\end{equation}
where $\overline{M}_{\rm UV}(M_{\rm h})$ is the mean UV absolute magnitude associated with a halo of mass $M_{\rm h}$, and $\sigma_{\rm UV}(M_{\rm h})$ characterizes the scatter in this relation. Unlike models that assume a constant dispersion \citep{Venditti2025}, we allow the scatter to depend on halo mass according to
\begin{equation}
\sigma_{\rm UV}(M_{\rm h})
=
\sigma_0
\left(\frac{M_{\rm h}}{M_{\rm pivot}}\right)^\beta,
\qquad
M_{\rm pivot}=10^8\,M_\odot.
\label{eq:popiii_scatter}
\end{equation}
The parameter $\sigma_0$ specifies the scatter at the pivot mass, while $\beta$ determines how the scatter changes with halo mass. The case $\beta=0$ recovers a mass-independent dispersion. This parametrization allows us to investigate whether the observed UVLF favours enhanced stochasticity in the luminosities of halos of different masses. We obtain the mean UV luminosity from the halo star-formation rate (SFR) using
\begin{equation}
\overline{L}_{\rm UV}(M_{\rm h})
=
\frac{\dot{M}_{\star}^{\rm III}(M_{\rm h})}
{\kappa_{\rm UV}},
\label{eq:popiii_luminosity}
\end{equation}
where $\kappa_{\rm UV}=1.15\times10^{-28}\,
(M_\odot\,{\rm yr}^{-1})/
({\rm erg\,s}^{-1}\,{\rm Hz}^{-1})$ is the adopted SFR-to-UV-luminosity conversion factor \citep{madau2014cosmic}. The corresponding absolute magnitude is
\begin{equation}
\overline{M}_{\rm UV}(M_{\rm h})
=
51.63
-
2.5\log_{10}\left[
\frac{\overline{L}_{\rm UV}(M_{\rm h})}
{{\rm erg\,s}^{-1}\,{\rm Hz}^{-1}}
\right].
\label{eq:popiii_magnitude}
\end{equation}

We use the model from \citet{Cruz2025} for the average SFR from luminous galaxies in an individual halo of systems hosted in halos of mass M$_h$ 
\begin{equation}
\dot{M}_{\star}^{\rm III}(M_{\rm h})
=
10^{\log_{10}\epsilon_\star}\,
f_{\rm b}M_{\rm h}\,
f_{\rm duty}^{\rm III}(M_{\rm h}) \, ,
\label{eq:popiii_sfr}
\end{equation}
where $f_{\rm b}=0.16$ is the cosmic baryon fraction and $\log_{10}\epsilon_\star$ is a free parameter controlling the normalization of the SFR. The duty cycle is parametrized as
\begin{equation}
f_{\rm duty}^{\rm III}(M_{\rm h})
=
\exp\left(-\frac{M_{\rm mol}}{M_{\rm h}}\right)
\exp\left(-\frac{M_{\rm h}}{M_{\rm up}}\right),
\label{eq:popiii_duty}
\end{equation}
where $M_{\rm mol}$ denotes the molecular-cooling threshold and $M_{\rm up}$ sets the characteristic upper mass scale for Pop-III star formation. The first exponential suppresses the contribution from halos below the molecular-cooling scale, whereas the second suppresses the contribution from halos substantially more massive than $M_{\rm up}$. Thus, the duty cycle describes the mass-dependent fraction of halos contributing to Pop-III star formation, with both mass scales treated as free parameters in our analysis.

The model UVLF is obtained by numerically integrating Eq.~\eqref{eq:popiii_uvlf} over halo masses. In our analysis, we evaluate it at 500 equally spaced magnitudes over $-24\leq M_{\rm UV}\leq-19$. To compare the model with observations, we adopt the Schechter parametrization of the UVLF \citep{schechter1976analytic},
\begin{equation}
\Phi_{\rm Sch}(M_{\rm UV})
=
0.4\ln 10\,\phi_\star
\,x^{\alpha+1}e^{-x},
\qquad
x=10^{-0.4(M_{\rm UV}-M_\star)},
\label{eq:schechter_uvlf}
\end{equation}
where $M_\star$, $\phi_\star$, and $\alpha$ denote the characteristic magnitude, normalization, and faint-end slope, respectively. At each redshift, we use the corresponding Schechter parameters and their reported uncertainties from \citet{harikane2025jwst} to construct the target UVLF. We infer the model parameters using the affine-invariant ensemble sampler implemented in \texttt{emcee}\citep{foreman2013emcee}. The parameter vector is
\begin{equation}
\boldsymbol{\theta}
=
\left(
\log_{10}\epsilon_\star,\,
\log_{10}M_{\rm up},\,
\log_{10}M_{\rm mol},\,
\sigma_0,\,
\beta
\right),
\label{eq:popiii_parameter_vector}
\end{equation}
where the halo masses entering the logarithms are expressed in units of $M_\odot$. We adopt uniform priors over the parameters as follows:
\begin{align}
-6 &< \log_{10}\epsilon_\star < 0,\\\nonumber
6 &< \log_{10}(M_{\rm up}/M_\odot) < 12,\\\nonumber
6 &< \log_{10}(M_{\rm mol}/M_\odot) < 12,\\ \nonumber
0.01 &< \sigma_0 < 1,\\ \nonumber
-0.2 &< \beta < 0.2.
\end{align}

\begin{figure}[h!]
    \centering
    \includegraphics[width=16cm,height=10cm]{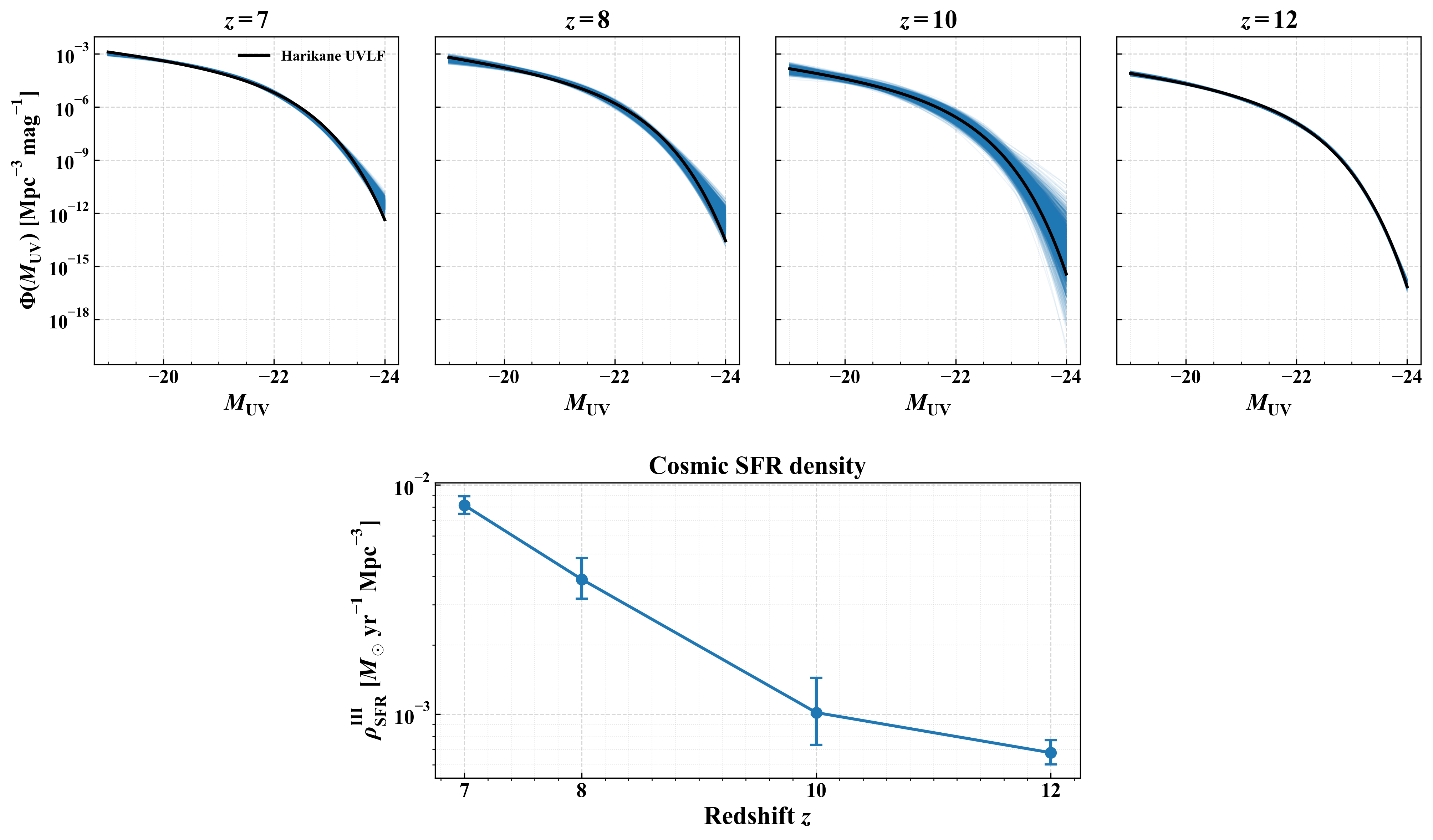}
    \caption{JWST UVLF fits at different redshifts. The blue curves show 2000 individual UVLF realizations drawn from the MCMC posterior samples, illustrating the range of models consistent with the observations. The cosmic star-formation-rate density (CSFRD) as a function of redshift, which decreases towards higher redshifts, primarily reflecting the declining abundance of halos of a given mass.}
    \label{fig:rhosfr_popiii}
\end{figure}

The likelihood is constructed in logarithmic UVLF space, assuming Gaussian errors on $\log_{10}\Phi_{\rm UV}$. For a model prediction $\Phi_{\rm model}$ and target UVLF $\Phi_{\rm Sch}$, we consider the likelihood of the form
\begin{equation}
\ln\mathcal{L}(\boldsymbol{\theta})
=
-\frac{1}{2}
\sum_i
\left[
\frac{
\log_{10}\Phi_{\rm Sch}(M_{{\rm UV},i})
-
\log_{10}\Phi_{\rm model}(M_{{\rm UV},i}\mid\boldsymbol{\theta})
}{
s_i
}
\right]^2,
\label{eq:popiii_likelihood}
\end{equation}
where $s_i$ denotes the adopted uncertainty in the logarithmic UVLF. We estimate these uncertainties using upper and lower UVLF envelopes obtained by varying the Schechter parameters according to the mean of their reported upper and lower errors. The logarithmic uncertainty is approximated as half the separation between the two envelopes, with a minimum value of $0.03$ dex. We sample the posterior using 30 walkers, with $10^5$ burn-in and $10^5$ production steps at each redshift. The resulting UVLF fits (upper panel of Fig. \ref{fig:rhosfr_popiii}) provide a redshift-dependent description of Pop-III source abundances, allowing us to explore the halo masses and star-formation efficiencies consistent with the observations.

 From the resulting posterior samples, we obtain the median and the central $68\%$ credible intervals (C.I.) of the model parameters. We also propagate the posterior uncertainties into the predicted UVLF and the halo SFR as a function of mass $\dot{M_{*}^{\rm III}}(M_h)$, to obtain the cosmic SFR density (CSFRD), which is calculated using
\begin{equation}
\rho^{\rm Pop-III}_{\rm SFR}(z)
=
\int dM_{\rm h}\,
\frac{dn}{dM_{\rm h}}(M_{\rm h},z)
\dot{M}_{\star}^{\rm III}(M_{\rm h}),
\label{eq:popiii_csfrd}
\end{equation}
 The inferred model parameters after fitting the UVLF are used to calculate CSFRD, which is shown in the lower panel of Fig. \ref{fig:rhosfr_popiii}. The uncertainty on the CSFRD estimate for Pop-III sources 
 is propagated from the posterior samples of the model parameters obtained from the MCMC analysis.  The resulting CSFRD with uncertainty is also mentioned below at different redshifts: 
\begin{align}\label{eq:csfrd}
\rho_{\rm SFR}^{\rm Pop-III}(z=7) &=
8.16^{+0.77}_{-0.68}\times10^{-3},\nonumber\\
\rho_{\rm SFR}^{\rm Pop-III}(z=8) &=
3.87^{+0.92}_{-0.68}\times10^{-3},\nonumber\\
\rho_{\rm SFR}^{\rm Pop-III}(z=10) &=
1.01^{+0.43}_{-0.28}\times10^{-3},\nonumber\\
\rho_{\rm SFR}^{\rm Pop-III}(z=12) &=
6.78^{+0.92}_{-0.76}\times10^{-4}
                                                                                                    \quad
M_\odot\,{\rm yr}^{-1}\,{\rm Mpc}^{-3}.
\end{align}
The inferred CSFRD exhibits a declining trend towards higher redshifts, reflecting the decreasing abundance of star-forming dark matter halos at earlier cosmic times. It is worth noting that our inferred CSFRD specifically traces Pop-III star formation, whereas the relation describes the global star-formation history, primarily the Pop-I and Pop-II stellar population \citet{madau2014cosmic}. At the redshifts considered in this analysis, Pop-II stars may already contribute significantly to the total CSFRD, while Pop-III formation may persist in pristine environments. Therefore, the lower CSFRD inferred here does not necessarily contradict the \citep{madau2014cosmic} relation, as the two estimates trace different stellar populations and their respective contributions to star formation.

\section{Signatures of Stellar Populations in the Stochastic GW Background} 

The CSFRD of Pop-III stars inferred from the JWST observations in the previous section provides a basis for modelling the population of their remnant BHs. Owing to their metal-free nature and consequently weaker stellar winds, Pop-III stars are expected to give rise to a population of relatively massive BHs \citep{kudritzki2002line,heger2003massive, Mapelli:2020vfa}. The GW  signals from BBH mergers at high redshifts, which are too faint to be resolved as individual events by the current GW detectors, contribute to the SGWB, unless the delay is close to the age of the Universe. In particular, the presence of massive BBHs can leave distinct signatures on the energy density spectrum of the SGWB. In this section, we model the population of BHs originating from Pop-III stars, as well as those originating from the metal-enriched Pop-I and Pop-II stars, and compute their corresponding contributions to the SGWB. We adopt the Pop-III SFR inferred from the JWST observations in the previous section at high redshifts ($z \geq 7$), while using the Madau-Dickinson SFR \citep{madau2014cosmic} at lower redshifts ($z < 7$). Subsequently, we use the SGWB measurements from LIGO--Virgo--KAGRA (LVK) \citep{LIGOScientific:2014pky, VIRGO:2014yos, KAGRA:2020tym} to constrain the BBH merger rate and explore the implications for the Pop-III stellar population inferred from JWST observations.

\subsection{Astrophysical Population of Binary Black Holes}

\subsubsection{Merger Rate of Binary Black Holes}

The differential merger rate of BBHs with component masses $m_1$ and $m_2$ ($m_2\leq m_1$) at a merger redshift $z_m$ can be written as 
\begin{align}\label{eq:rate1}
    \mathcal{R}_{\rm{GW}}(z_m,m_1,m_2) = R^{\rm Pop-I/Pop-II}_{\rm BBH}(z_m) \,
    &P_{\rm Pop-I/Pop-II}(m_1,z_m) P_{\rm Pop-I/Pop-II}(m_2,z_m) \\ \nonumber & + R^{\rm Pop-III}_{\rm BBH}(z_m) \,
    P_{\rm Pop-III}(m_1,z_m) P_{\rm pop-III}(m_2,z_m),
\end{align}
where the first term and the second term denote the contribution from BHs of two kinds, namely Pop-I/Pop-II ($z < 7$) and Pop-III ($z \geq 7$) origin, which will be denoted by \texttt{"X"} henceforth. The term $R^{\rm X}_{\rm BH}(z_m)$ denotes the merger rate of BBHs per unit comoving volume, and $P_{\rm X}(m_1, z_m)$ and $P_{\rm X}(m_2, z_m)$ denotes respectively the component masses of the BBHs population. The individual BBH merger rate becomes 
\begin{equation}
    R^{X}_{\rm BBH}(z_m)= 
    \frac{ R_0 
    \displaystyle\int_{z_m}^{\infty} dz_f 
    \frac{dt}{dz_f}
   P^{\rm X}_{\rm td}\left(t(z_m)-t(z_f)\right)
    \rho^{\rm X}_{\rm SFR}(z_f)
    }{
    \displaystyle\int_{0}^{\infty} dz_f
    \frac{dt}{dz_f}
    \bigg[P^{\rm Pop-I/Pop-II}_{\rm td}\left(t(z_m)-t(z_f)\right)
    \rho^{\rm Pop-I/Pop-II}_{\rm SFR}(z_f) + P^{\rm Pop-III}_{\rm td}\left(t(z_m)-t(z_f)\right)
    \rho^{\rm Pop-III}_{\rm SFR}(z_f) \bigg]
    },
    \label{eq:merger_rate}
\end{equation}
where $R_0$ is the local BBH merger rate, $z_f$ is the 
formation redshift of the progenitor stars,  $t(z)$ is 
the cosmic time at redshift $z$, and P$^{X}_{\rm t_d}\left(t(z_m)-t(z_f)\right)$ denotes the delay time distribution between formation of a star and merging of BBH. The corresponding total source-frame BBH merger rate  per unit comoving volume  $R_{\rm BBH}(z_m)$ 
as
\begin{align}
    R_{\rm BBH}(z_m) =& R^{\rm Pop-I/Pop-II}_{\rm BBH}(z_m) + R^{\rm Pop-III}_{\rm BBH}(z_m),
    \label{eq:merger_rate}
\end{align}
 We adopt the Madau--Dickinson 
SFR density \citep{madau2014cosmic} at $z_f < 7$ for Pop-I/Pop-II stars, which is given by
\begin{equation}
    \rho^{\rm Pop-I/Pop-II}_{\rm SFR}(z_f)  = 
    0.015 \frac{(1+z_f)^{2.7}}
    {1+\left(\frac{1+z_f}{2.9}\right)^{5.6}}
    \, \rm{M}_\odot \, {\rm yr}^{-1} \, {\rm Mpc}^{-3},
\end{equation}
while at $z_f \geq 7$, we adopt the Pop-III SFR density ($\rho_{\rm SFR}^{\rm Pop-III}$)
inferred from the JWST observations in the previous section (see Eq. \eqref{eq:csfrd}). The combined CSFRD is therefore given by
\begin{equation}
    \rho_{\rm SFR}(z_f) =
    \begin{cases}
        \rho_{\rm SFR}^{\rm Pop-I/Pop-II}(z_f), & z_f < 7,\\
        \rho_{\rm SFR}^{\rm Pop-III}(z_f), & z_f \geq 7.
    \end{cases}
    \label{eq:combined_sfr}
\end{equation}

The distribution $P^{\rm X}_{\rm td}(t_d)$ is modeled as a power-law
\begin{equation}
    P^{\rm X}_{\rm td}(t_d) \propto
    \begin{cases}
        0, & t_d < t^{\rm X}_{\rm min},\\
        t_d^{-\kappa(\rm X)}, & t_d \geq t^{\rm X}_{\rm min},
    \end{cases}
\end{equation}
where $t^{\rm X}_{\rm min}$ is the minimum value of the delay time and 
$\kappa (\rm X)$ characterizes the slope of the delay-time distribution for BBHs. The delay time distribution for Pop-I, Pop-II, and Pop-III stars can vary significantly, depending on their formation host galaxy and merging mechanism. However, the theoretical prediction for the delay time distribution is poorly understood and also depends on modeling assumptions. So, we vary the delay time distribution from about 500 Myr to 2 Gyr. 

\subsubsection{Mass Distribution of Binary Black Holes}

We adopt a Power-law + Gaussian model for the mass distribution 
of both the component masses of the BHs originating from stars formed at $z < 7$
\citep{abbott2023population,abac2025gwtc}, given by 
\begin{equation}
    P_{\rm Pop-I/Pop-II}(m, z_m) \equiv P_{\rm Pop-I/Pop-II}(m) = 
    (1-\lambda)\mathcal{P}(m,\gamma_1)
    + \lambda\,\mathcal{G}(m,M_{\mu},\sigma_m),
    \label{eq:mass_distribution_pop12}
\end{equation}
where $\mathcal{P}(m,\gamma_1) \propto m^{\gamma_1}$, and 
$\mathcal{G}(m,M_{\mu},\sigma_m)$ are the normalized power-law 
and Gaussian distributions, respectively, defined within 
the adopted mass range. Here, $\gamma_1$ is the power-law 
index, $\lambda$ is the relative fraction of the Gaussian 
component, and $M_{\mu}$ and $\sigma_m$ are the mean and 
standard deviation of the Gaussian component, respectively. For component masses of BHs originating from stars formed at $z \geq 7$, 
which we assume to be predominantly associated with metal-free 
Pop-III stars, we adopt a power-law mass  distribution extending to higher BH masses, given by 
\begin{align}
    P_{\rm Pop-III}(m,z_m) \equiv P_{\rm Pop-III}(m) \propto m^{\gamma_2},
\label{eq:mass_distribution_pop3}
\end{align}
where $\gamma_2$ is the power-law index of the mass distribution for Pop-III BHs. A value of $\gamma_2 >0$ would denote a top-heavy distribution; on the other hand, $\gamma_2<0$ would denote a bottom-heavy Pop-III mass distribution. $\gamma_2 =0$ would be a flat distribution allowing all masses equally.

\subsection{SGWB from a astrophysical population of  BBHs}

The SGWB energy density spectrum, $\Omega_{\rm GW}(f)$, is 
defined as the GW energy density per logarithmic frequency 
interval, normalized by the critical energy density of the 
Universe, $\rho_c c^2$, where $\rho_c = 3H_0^2/(8\pi G)$. 
The SGWB energy density spectrum arising from a cosmological population of unresolved BBHs can be 
written as \citep{phinney2001practical}
\begin{equation}
    \begin{aligned}
        \Omega_{\rm GW}(f) = 
        \frac{1}{\rho_c c^2}
        \int_{m_{\rm min}}^{m_{\rm max}} dm_1
        \int_{m_{\rm min}}^{m_{\rm max}} dm_2
        \int_{z_{\rm min}}^{\infty} dz \,
        f_r \frac{dV_c}{dz} \left[ \frac{\mathcal{R}_{\rm GW}(z,m_1,m_2)}{1+z}
        \right] \left[ \frac{1+z}{4\pi d_L^2 c} \frac{dE_{\rm GW}}{df_r}
        \right],
    \end{aligned}
    \label{eq:SGWB}
\end{equation}
where $d_L$ is the luminosity distance to the source, 
$dV_c/dz$ is the differential comoving volume element, 
and $f_r = f(1+z)$ is the source-frame GW frequency 
corresponding to the observed frequency $f$, 
and $dE_{\rm GW}/df_r$ is the GW energy emitted by an 
individual BBH per unit source-frame frequency. The lower 
limit of the redshift integral, $z_{\rm min}$, represents 
the redshift beyond which individual GW sources remain unresolved by the detectors. The resulting SGWB spectrum receives contributions from 
both the BH population originating from Pop-III stars and those originating from Pop-I and Pop-II stars. The relative contribution of these populations depends on their 
star-formation histories, merger delay-time distributions, 
and underlying BH mass distributions. 

In addition to the energy density spectrum, the spectral covariance of the SGWB provides a complementary observable to probe the underlying BBH population \citep{sah2024non,Sah:2025agw}.  Given the discrete and transient nature of individual BBH merger signals, the SGWB can exhibit temporal fluctuations that induce correlations between different 
frequency bins. These correlations depend on the merger rate, mass distribution, and redshift evolution of the underlying BBH population. In this analysis, we do not include the spectral covariance owing to its limited sensitivity to the BBH merger rate compared to the energy density spectrum with current GW observations. Nevertheless,  its importance lies in its ability to help break degeneracies between BBH population parameters that arise when using the SGWB energy density spectrum alone \citep{sah2024non}. {Recent studies have also demonstrated the importance of inter-frequency correlations in improving the sensitivity to the intermittent BBH background \citep{boybeyi2026unifying}.}

\subsection{Constraint on the high-redshift BBH merger rate from LVK SGWB data}

\begin{figure}[h!]
    \centering
    \includegraphics[width=0.8\textwidth]{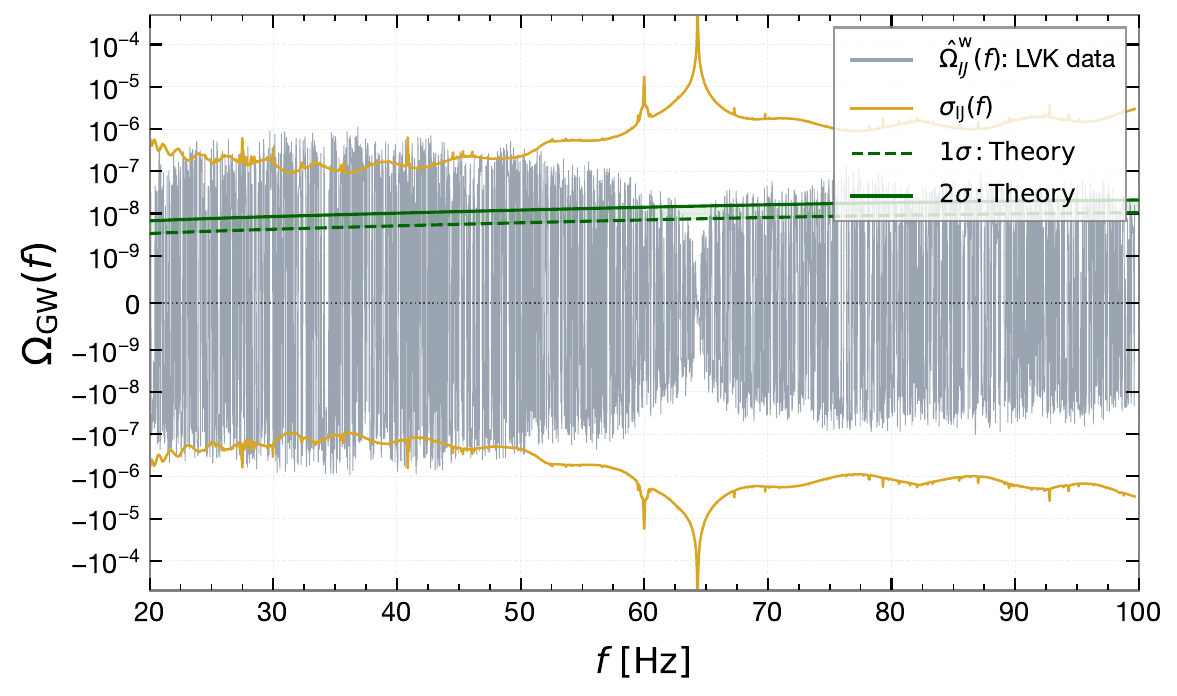}
    \caption{The Inverse-variance-weighted SGWB estimator, $\hat{\Omega}^{\rm w}_{IJ}(f)$, obtained from the GW strain data of the LIGO Hanford and Livingston detectors. The dashed and solid green curves show the theoretical SGWB spectra for the fiducial population models, rescaled such that their amplitudes at the reference frequency, $f_{\rm ref}$, match $\sigma^{\rm opt}_{IJ}$ and $2\sigma^{\rm opt}_{IJ}$,  respectively. The lines in yellow denote the envelop of $\sigma_{\rm IJ}(f)$.}
    \label{fig:SGWB}
\end{figure}

The SGWB is measured by cross-correlating the strain data 
from pairs of GW detectors. The cross-correlation estimator 
for a detector pair $IJ$ is given by \citep{abbott2021upper,abac2025upper, LIGOScientific:2026mjf} 
\begin{equation}
    \hat{\Omega}_{IJ}(f) =
    \frac{2\,{\rm Re}[\tilde{s}_I^*(f)\tilde{s}_J(f)]}
    {T\,\gamma_{IJ}(f)S_0(f)},
\end{equation}
where $\tilde{s}_I(f)$ is the Fourier transform of the strain 
data, $T$ is the segment duration, $\gamma_{IJ}(f)$ is the 
overlap reduction function, and 
$S_0(f)=3H_0^2/(10\pi^2f^3)$. In the weak-signal limit, 
the variance of the estimator is given by
\begin{equation}
    \sigma_{IJ}^2(f) \simeq
    \frac{1}{2T\Delta f}
    \frac{P_I(f)P_J(f)}
    {\gamma_{IJ}^2(f)S_0^2(f)},
\end{equation}
where $P_I(f)$ and $P_J(f)$ are the one-sided strain power 
spectral densities of the respective detectors noise, and 
$\Delta f$ is the frequency resolution. For a given theoretical SGWB spectrum template, the optimal estimator 
and its variance are obtained by combining different 
frequency bins as \citep{abbott2021upper,abac2025upper} 
\begin{align}
    \hat{\Omega}^{\rm opt}_{IJ} & \equiv \Omega^{\rm m}_{\rm GW}(f_{\rm ref}) 
    \frac{\sum\limits_{f} \Omega^{\rm m}_{\rm GW}(f)~\hat{\Omega}_{IJ}(f)~
    \sigma_{IJ}^{-2}(f)}
    {\sum\limits_{f} (\Omega^{\rm m}_{\rm GW}(f)\sigma_{IJ}^{-1}(f))^{2}},\\
    \sigma^{\rm opt}_{IJ} &=
    \frac{\Omega^{\rm m}_{\rm GW}(f_{\rm ref})}{\sqrt{\sum\limits_{f} (\Omega^{\rm m}_{\rm GW}(f)\sigma_{IJ}^{-1}(f)})^{2}},
\end{align}
where $\Omega^{\rm m}_{\rm GW}$ is the template of SGWB obtained from the population model discussed in the last section, and $f_{\rm ref}$ denotes the reference frequency. {The grey curve in Fig. \ref{fig:SGWB} shows the inverse-variance-weighted SGWB estimator obtained using the  GW strain data from the LIGO-Hanford and LIGO-Livingston detectors during the O3 and O4a observing runs  \citep{abbott2023open,abac2026open}. The weighted estimator 
is defined as}
\begin{equation}
    \hat{\Omega}^{\rm w}_{IJ}(f) =    \frac{\hat{\Omega}_{IJ}(f)\,\sigma_{IJ}^{-2}(f)}
    {\frac{1}{N_f}\sum_f \sigma_{IJ}^{-2}(f)},
\end{equation}
where $N_f$ is the total number of frequency bins. The weighting 
accounts for the frequency-dependent sensitivity of the detector 
baseline, assigning greater weight to frequency bins with 
smaller measurement uncertainties. 

For comparison, we also show the theoretical SGWB spectra for the fiducial population models.  The fiducial values of the population parameters are chosen to be  $t_{\rm min}^{\rm Pop-I/Pop-II}=1~{\rm Gyr}$, 
$t_{\rm min}^{\rm Pop-III}=1~{\rm Gyr}$, $\kappa = 1$,
$\gamma_1=-2.3$, $\gamma_2=-1.5$, 
$M_\mu=45~M_\odot$, $\sigma_m=5~M_\odot$, $\lambda=0.15$, 
$m_{\rm min}^{\rm Pop-I/Pop-II}=5~M_\odot$, 
$m_{\rm max}^{\rm Pop-I/Pop-II}=100~M_\odot$, 
$m_{\rm min}^{\rm Pop-III}=100~M_\odot$, and $m_{\rm max}^{\rm Pop-III}=350~M_\odot$. The dashed and solid green curves are obtained by rescaling the theoretical SGWB spectrum such that its amplitude at the reference frequency, $f_{\rm ref}$,  matches $\sigma^{\rm opt}_{IJ}$ and $2\sigma^{\rm opt}_{IJ}$, respectively.

The optimal estimator and its associated uncertainty are 
used to obtain an upper limit on the SGWB amplitude, 
$\Omega^{\rm upper}_{\rm GW}(f_{\rm ref})$, at the $95\%$ 
C.I. Since the SGWB 
energy density in Eq.~\eqref{eq:SGWB} scales linearly with 
the normalization of the merger rate for a given population 
model, this upper limit can be translated into a 
model-dependent upper limit on the BBH merger rate as
\begin{equation}
    R^{\rm upper}_{\rm BH}(z_{\rm ref}) =
    R^{\rm m}_{\rm BH}(z_{\rm ref})
    \frac{\Omega^{\rm upper}_{\rm GW}(f_{\rm ref})}
    {\Omega^{\rm m}_{\rm GW}(f_{\rm ref})},
    \label{eq:R_upper}
\end{equation}
where $R^{\rm m}_{\rm BH}(z_{\rm ref})$ is the merger rate 
at the reference redshift $z_{\rm ref}$ used to construct the theoretical SGWB template. The resulting upper limit depends on the assumed BH mass distribution, star formation history, and merger delay-time distribution.

\begin{figure}[h!]
    \centering
    \includegraphics[width=16cm,height=6.5cm]{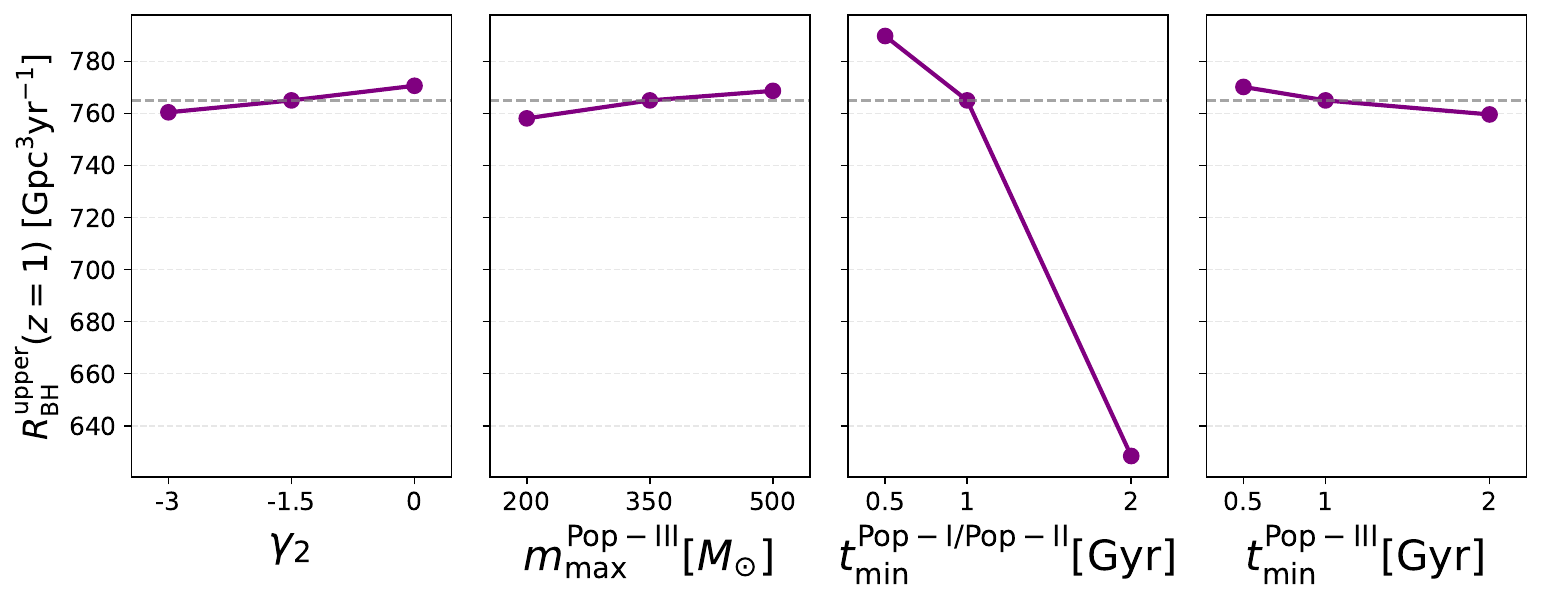}
    \caption{Upper limits on the BBH merger rate, $R_{\rm BH}^{\rm upper}(z =1)$, for different 
    choices of population parameters.}
    \label{fig:R_upper}
\end{figure}

In Fig. \ref{fig:R_upper}, we present the upper limits on the BBH merger 
rate at a representative redshift of $z=1$, 
$R^{\rm upper}_{\rm BH}(z=1)$, for different population models, 
obtained using the GW strain data from the LIGO-Hanford and 
LIGO-Livingston detectors during the third (O3) and first part of the fourth observation (O4a) observing runs \citep{abbott2023open,abac2026open}. To investigate the dependence of the inferred upper limits on the underlying population properties, we vary $t_{\rm min}^{\rm Pop-I/Pop-II}$, $t_{\rm min}^{\rm Pop-III}$, $\gamma_2$, and $m_{\rm max}^{\rm Pop-III}$ individually, while keeping the remaining parameters fixed at their fiducial values. Across the population models considered in this analysis, the upper limits on the BBH merger rate at $z=1$ range from {$628~{\rm Gpc}^{-3}\,{\rm yr}^{-1}$ to  $790~{\rm Gpc}^{-3}\,{\rm yr}^{-1}$} at 95\% C.I. Despite the relatively narrow range of the inferred upper limits, we emphasize that these constraints remain conditional on the assumed star-formation history and the adopted BH population models. 

{The BBH merger rate inferred from individually resolved GW events in GWTC-4.0 \citep{abac2025gwtc} is lower than the upper limits 
obtained in this analysis. Adopting the median values of the merger rate and its redshift evolution parameter reported in  GWTC-4.0, the merger rate extrapolated at $z=1$ is approximately $160~{\rm Gpc}^{-3}\,{\rm yr}^{-1}$, which is a factor of four to five below our upper limits. However, the vast majority of individually resolved BBHs are at $z\lesssim1$, with limited 
observational information on the merger history at higher redshifts. The SGWB, however, receives contributions from BBH mergers over a broader redshift range and can provide a direct constrain on the merger history at higher redshifts.}

We do not perform a joint Bayesian inference of the population 
parameters, as the current SGWB sensitivity is insufficient to 
distinguish between different population models, resulting in 
potentially prior-dominated posteriors \citep{sah2024non}. We therefore restrict this first analysis to deriving astrophysical population model-dependent upper limits on the BBH merger rate.

\section{Conclusion}

In this work, we estimate the CSFRD of Pop-III stars by modeling the UV luminosity functions inferred from high-redshift JWST observations, and explore its impact on the SGWB detectable from LVK data.  We subsequently combine this high-redshift star formation history with the Pop-I and Pop-II contributions from the Madau-Dickinson SFR at lower redshifts to model both populations of stars consistent with the current JWST observations. By using an SFR model and different astrophysical population of BBH formation scenarios, we construct a cosmological population of remnant BBHs and the resulting SGWB signal from both first-generation BHs (from Pop-III stars) and the Pop-I and Pop-II BHs (from Pop-I and Pop-II stars). Using the GW strain data from the LVK O3 and O4a observing runs, we obtain upper limits on the BBH merger rate at z=1, ranging between {$628$ and $790 ~{\rm Gpc}^{-3}\,{\rm yr}^{-1}$} for the population models considered in this analysis. These constraints remain conditional on the assumed star-formation history, BH mass distributions, and merger delay-time distributions.

Our study provides the first complementary multi-messenger framework for testing the Pop-III interpretation of high-redshift JWST observations. Improved sensitivity to the SGWB in future GW observations will enable its detection (or tighter constraints), shedding light on the formation and evolution of the first stars and BBHs. A comprehensive understanding of early star formation requires combining complementary probes. In particular, the redshift evolution and spatial fluctuations of the redshifted 21-cm signal can independently constrain the properties of the first stars and their impact on the thermal and ionization history of the intergalactic medium \citep{PritchardLoeb2012, Furlanetto2006}. CMB observables, including the optical depth to reionization, CMB lensing, and the kinetic Sunyaev--Zel'dovich (kSZ) effect, provide complementary information on the ionization history, projected matter distribution, and free-electron momentum and inhomogeneities. Joint analyses of CMB lensing and kSZ observables with JWST galaxy measurements can further distinguish changes in early galaxy astrophysics from modifications to the underlying cosmological model \citep{Mehta:2025xwf,mehta2026cmbsecondarymeasurementsrule}. Combined with high-redshift galaxy clustering, stellar mass functions \citep{Dalmasso2024}, and emission signatures of metal-free stellar populations \citep{Schaerer2008}, these probes offer a comprehensive approach to understanding the formation of the first stars and galaxies and their role in shaping the early Universe.

\section*{ACKNOWLEDGMENT}
    The authors are grateful to Shivaraj Kandhasamy for reviewing the manuscript and providing useful suggestions as a part of the LVK presentation and publication policy. This work is a part of the $\langle \texttt{data|theory}\rangle$ \texttt{Universe-Lab}, supported by the TIFR  and the Department of Atomic Energy, Government of India under
Project Identification No. RTI 4012. The authors express their gratitude to the $\langle \texttt{data|theory}\rangle$ \texttt{Universe-Lab} and the TIFR CCHPC facility for meeting the computational needs. We thank the LIGO-Virgo-KAGRA Collaboration for providing noise curves \citep{H1_O1, L1_O1, H1_O2, L1_O2, H1_O3a, L1_O3a, H1_O3b, L1_O3b, O4_noise, advLIGO}. LIGO, funded by the U.S. National Science Foundation (NSF), and Virgo, supported by the French CNRS, Italian INFN, and Dutch Nikhef, along with contributions from Polish and Hungarian institutes. The research leverages data and software from the Gravitational Wave Open Science Center, a service provided by LIGO Laboratory, the LIGO Scientific Collaboration, Virgo Collaboration, and KAGRA. Advanced LIGO's construction and operation receive support from STFC of the UK, Max-Planck Society (MPS), and the State of Niedersachsen/Germany, with additional backing from the Australian Research Council. Virgo, affiliated with the European Gravitational Observatory (EGO), secures funding through contributions from various European institutions. Meanwhile, KAGRA's construction and operation are funded by MEXT, JSPS, NRF, MSIT, AS, and MoST. This material is based upon work supported by NSF’s LIGO Laboratory which is a major facility fully funded by the National Science Foundation. The following packages were used for this work:  Astropy \citep{astropy:2018},
, NumPy \citep{harris2020array}
CAMB \citep{2011ascl.soft02026L}, SciPy \citep{2020SciPy-NMeth}, SymPy \citep{10.7717/peerj-cs.103}, Matplotlib \citep{Hunter:2007}, emcee \citep{foreman2013emcee}, hmf \citep{Murray:2021}, Ray \citep{moritz2018ray}, GWpy \citep{macleod2021gwpy}, and Pandas \citep{McKinney.2010}. 

\bibliographystyle{aasjournalv7}

\bibliography{references}{}

\end{document}